\documentclass[11pt]{article}

\usepackage{multirow}
\usepackage{graphicx}
\usepackage{caption}
\usepackage{helvet} 
\usepackage{sfmath} 
\usepackage{amsmath}
\usepackage{adjustbox}
\usepackage{array}
\usepackage{subcaption}
\usepackage{float}
\usepackage{url}

\usepackage[margin=0.5in]{geometry}

\begin{document}


\title{\vspace{-12mm}Contour-Driven Attention Mechanisms for Improved Cross-Modal Image Synthesis in Brain
Cancer: A Two-Stage Approach%
\thanks{An earlier version of this work was presented at the 66th Annual Meeting \& Exhibition of the American Association of Physicists in Medicine (AAPM), Los Angeles, California, USA, July 21-25, 2024.
This preprint reproduces the content as presented, with references added.}}

\author{%
Syeda Narjis Fatima\thanks{Corresponding author: \texttt{[sfatima@usc.edu, ssnarjis@gmail.com]}}~, Lijun Ma, Eric Chang\\[1mm]
\normalsize Department of Radiation Oncology, Keck School of Medicine of USC, Los Angeles, CA, USA}

\date{}
\maketitle

\noindent \textbf{Purpose:}

\noindent To present a two-stage attention aware neural network architecture for modeling and integrating contour-conditioned context (Ctx) to improve cross-modal image-to-image translation (CMIT) tasks using paired data for brain cancer.

\noindent \textbf{Methods:}

\noindent Resampled data are extracted to investigate the effect of contour  dependencies between CT and MR images for cross-modal synthesis.

\noindent As the baseline test, we deploy a convolutional encoder decoder-based architecture for bimodal synthesis in two settings: prediction of MR using CT data (CTsMR) and vice versa. We then introduce a two-stage attention aware neural network architecture where the contribution of delineated structures to cross-modal image synthesis task is achieved by: (i) early, and (ii) late fusion of Ctx by exploiting contour maps for improved attention gating (AG), a mechanism directing focus to relevant features. Disentangled representation learning (DRL) in early and late fusion settings enables intermediate constructs to encode anatomical region-of-interests (ROIs) from contour data as augmented image channels.

\noindent CMIT is evaluated for fidelity, and quality between the synthesized targets and the paired ground truths. The performance is assessed in a subject independent setting by optimizing mean square error (MSE) loss for convergence.

\noindent \textbf{Results:}

\noindent Our cross-modal analysis demonstrated that modeling and incorporation of Ctx in the proposed two-stage models yield competitive performance and our work sets the first-in-class benchmark for potential reproducibility and generalizability of CT/MR image synthesis on the publicly available The Cancer Imaging Archive's (TCIA) (GLIS-RT) dataset. 

\noindent \textbf{Conclusion:}

\noindent This work demonstrated the proof-of-concept for synthesizing high fidelity and high-quality cross-modal CT and MR images using delineated structure ROIs encapsulated within the contour data. Our work suggests that contours derived from ROIs can be exploited to improve AG and enhance the overall fidelity of reconstructed images. These findings point to a new solution and its potentials in enhancing image synthesis processes for adaptive radiation therapy (ART).

\newpage

\section{Innovation and Impact}
\label{innovation}
\vspace{-4mm}
This study focuses on developing a novel approach for cross-modal image-to-image translation (CMIT) between computed tomography (CT) and magnetic resonance (MR) imaging modalities to enhance radiotherapy treatment and planning for brain cancer \cite{han2017mr, jin2019deep, liang2019generating, bahloul2024advancements, li2025multimodal}. The key contributions of the study are:
\vspace{-3mm}
\begin{itemize}
    \item Leveraging delineated radiotherapy structure (rt struct) sets for region-of-interest (ROI) based cross-modal synthesis \cite{dovletov2022improved, luo2024mask}.
    \vspace{-3mm}
    \item Proposing an iterative two-stage attention-aware synthesis framework for modeling and integrating contour-conditioned context (Ctx) in early and late fusion representations \cite{gong2024channel, wang2024structure}. 
    \vspace{-3mm}
    \item Introducing contour map based attention gating within a dual two-stage framework \cite{oktay2018attention, park2019semantic, kearney2020attention}.
    \vspace{-3mm}
    \item Establishing a first-in-class benchmark for CT/MR image synthesis on \textit{The Cancer Imaging Archive's (TCIA), Glioma Image Segmentation for Radiotherapy: Radiotherapy (RT) targets, barriers to cancer spread, and organs at risk (GLIS-RT) dataset} \cite{susharina2021glioma, shusharina2020cross, thummerer2025synthrad2025}, facilitating reproducibility and generalizability.
    \vspace{-3mm}
    \item Addressing the problem using paired data exclusively \cite{isola2017image, jin2019deep}, and mitigating sensitivity and alignment problems specific to unpaired training \cite{zhu2017unpaired, abu2021paired}. With performance benchmarks achieved using ground truth paired data, clinical utility of synthesized images can be assessed with higher confidence, facilitating larger clinical decision making and design compatibility with existing medical imaging workflows. 
\end{itemize}
\vspace{-10mm}
\section{Model}
\begin{figure}[H]
    \hspace{4mm}
    \begin{subfigure}[t]{0.50\textwidth}
        \centering 
        \includegraphics[width=\textwidth]{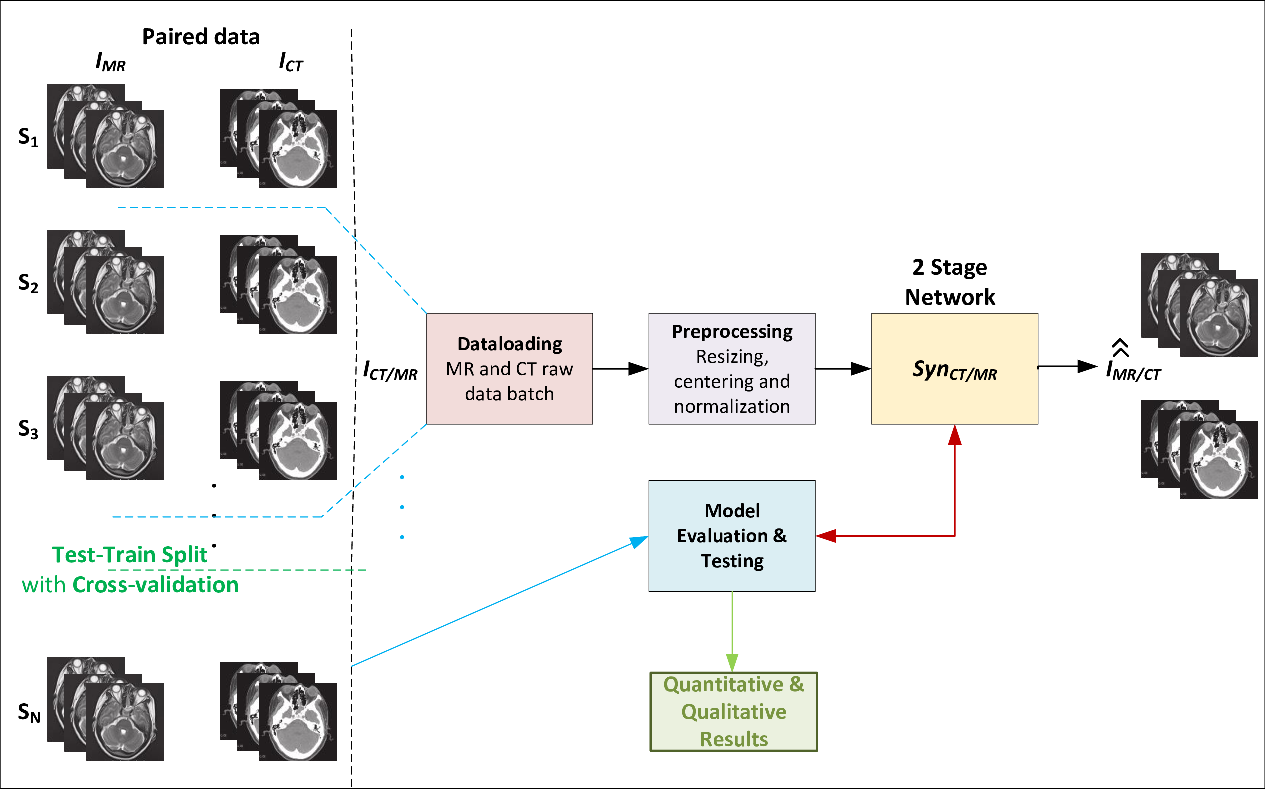}
        \caption{Block diagram of proposed framework. Networks $Syn_{CT}$  and $Syn_{MR}$ predict ($\widehat{\widehat{I}}_{CT}$) and  ($\widehat{\widehat{I}}_{MR}$) targets from MR ($I_{MR}$) and CT ($I_{CT}$) images, respectively.}
        \label{fig:overall}
    \end{subfigure} \hspace{8mm}     
    \begin{subfigure}[t]{0.38\textwidth}
        \centering
        \includegraphics[width=\textwidth]{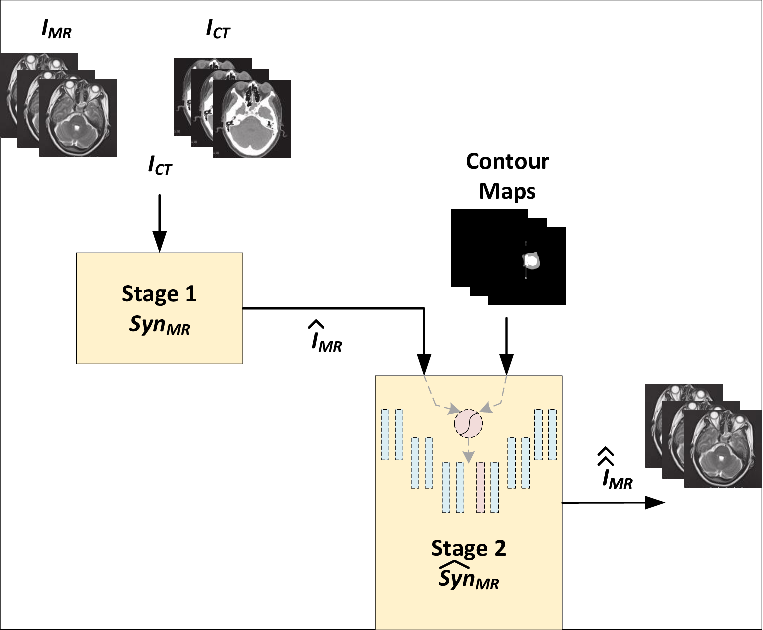}
        \caption{Block diagram of the two-stage (CTsMR) framework with attention gated contour-conditioning.}
        \label{fig:twostage}
    \end{subfigure}
    \vspace{-4mm}
    \caption{General block diagram of the proposed two-stage image synthesis frameworks.}
    \label{fig:main_and_twostage}
\end{figure}

\vspace{-4mm}
Figure \ref{fig:main_and_twostage} (a) illustrates the block diagram of the proposed two-stage cross-modal synthesis framework. For CT to MR synthesis, denoted as (CTsMR), with $I_{CT}$ as the input to the (CTsMR) network, the mapping can be represented by a function, $Syn_{MR}$, parameterized by weights $\theta_{MR}$ such that
$\widehat{I}_{MR}$=$Syn_{MR}({I}_{CT};\theta_{MR})$ where $\widehat{I}_{MR}$ is the estimated target output.
Similarly, for MR to CT synthesis, with $I_{MR}$ as the input to the (MRsCT) network, the mapping can be characterized by a function, $Syn_{CT}$ such that $\widehat{I}_{CT}$=$Syn_{CT}({I}_{MR};\theta_{CT})$ where $\widehat{I}_{CT}$ is the estimated target output.  
A more detailed depiction of the two-stage approach is presented in Figure \ref{fig:main_and_twostage} (b). The first stage network acts as our baseline \cite{ronneberger2015u} and generates predicted estimates for Stage 2. For CTsMR case, the output from Stage 1, $\widehat{I}_{MR}$, is integrated with the (Ctx) map, $c$, at Stage 2 in order to refine the synthesis using contour-conditioning based attention mechanism. The attention gate, $\alpha$, modulates the contribution of each pixel in the estimated MR target based on the corresponding pixel in $c$:
$\widehat{\widehat{I}}_{MR}$=$\alpha \cdot \widehat{I}_{MR} + (1-\alpha)\cdot(1-c) $.

Subsequently, contour map based attention gating assigns higher weights, $\widehat{\theta}_{MR}$, to regions bounded by ROI contour sequences. We hypothesize that the model captures higher correlation in regions of the synthesized target guided by these closed planar sequences such that the second stage mapping, $\widehat{Syn}_{MR}$ can be characterized as: $\widehat{\widehat{I}}_{MR}=\widehat{Syn}_{MR}(\widehat{I}_{MR};c,\widehat{\theta}_{MR})$, as also shown in Figure \ref{fig:main_and_twostage} (b).
Finally, the second stage outputs $\widehat{\widehat{I}}_{MR}$ and $\widehat{\widehat{I}}_{CT}$  for cases (CTsMR) and (MRsCT) are evaluated for performance against corresponding reference ground truths respectively. In this way, our bimodal synthesis framework synthesizes CT and MR modalities independently and iteratively. Furthermore, the proposed framework is modular and can be further extended to capture stage-wise cross-modal and cross-contour dependencies spatially and temporally. 
\vspace{-4mm}
\vspace{-5mm}

\vspace{-5mm}
\section{Key Results}
\vspace{-4mm}
\subsection{Dataset}
\begin{figure}[H]
    \begin{subfigure}[b]{0.24\textwidth}
        \centering
        \includegraphics[width=\textwidth]{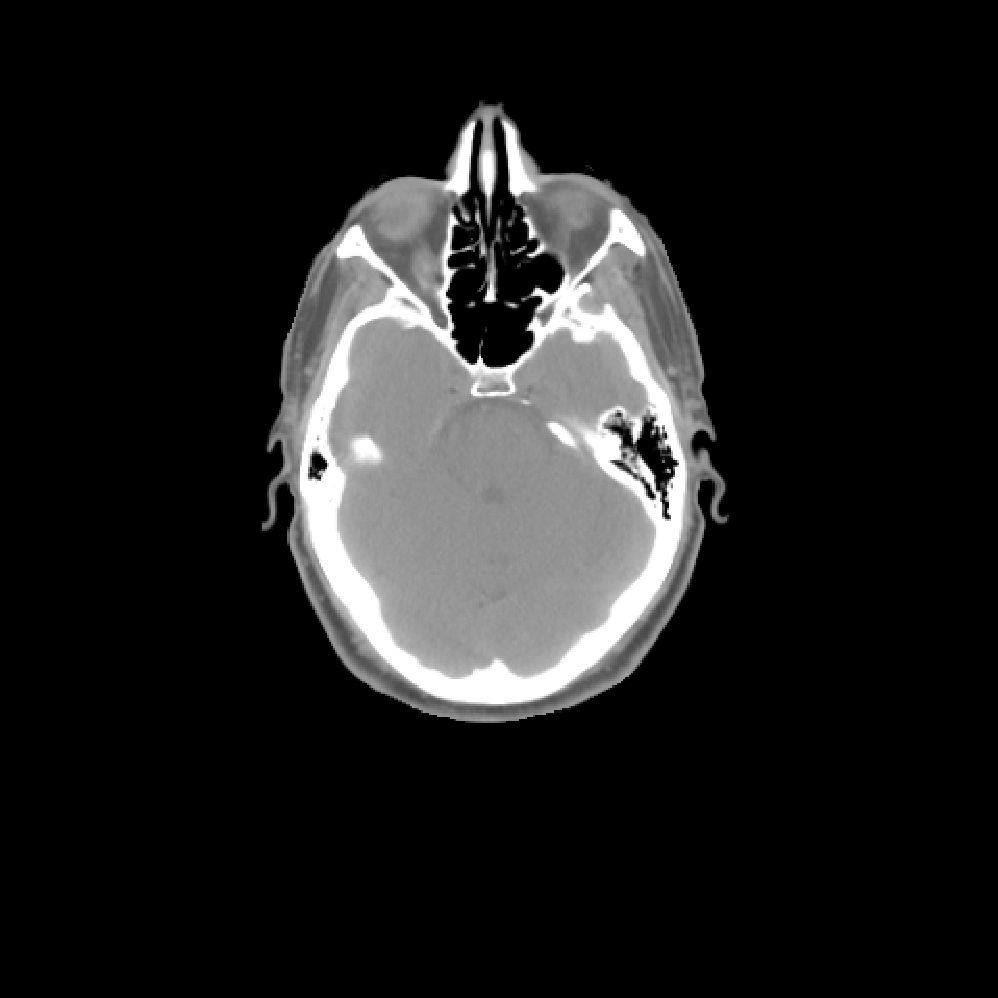}
        \caption{CT slice}
        \label{fig:suba}
    \end{subfigure}
    \hfill
    \begin{subfigure}[b]{0.24\textwidth}
        \centering
        \includegraphics[width=\textwidth]{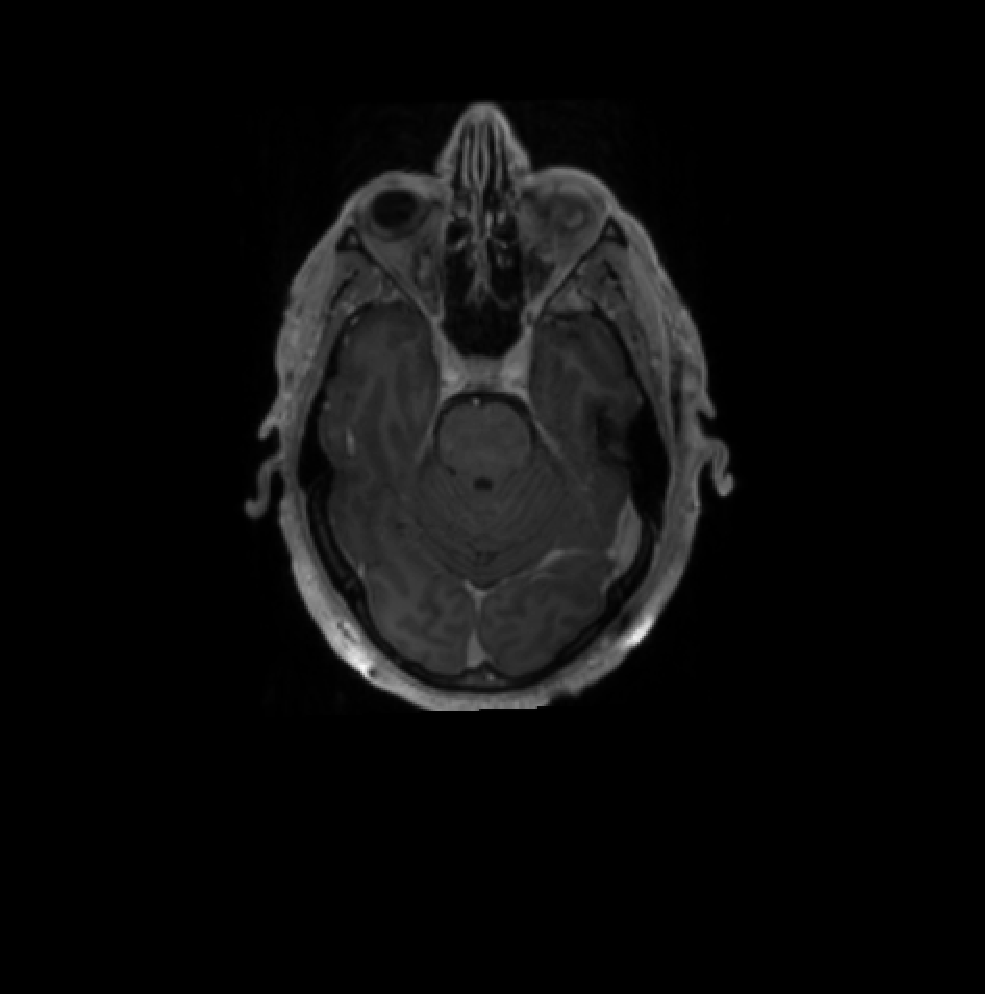}
        \caption{MR slice}
        \label{fig:subb}
    \end{subfigure}
    \hfill
    \begin{subfigure}[b]{0.24\textwidth}
        \centering
        \includegraphics[width=\textwidth]{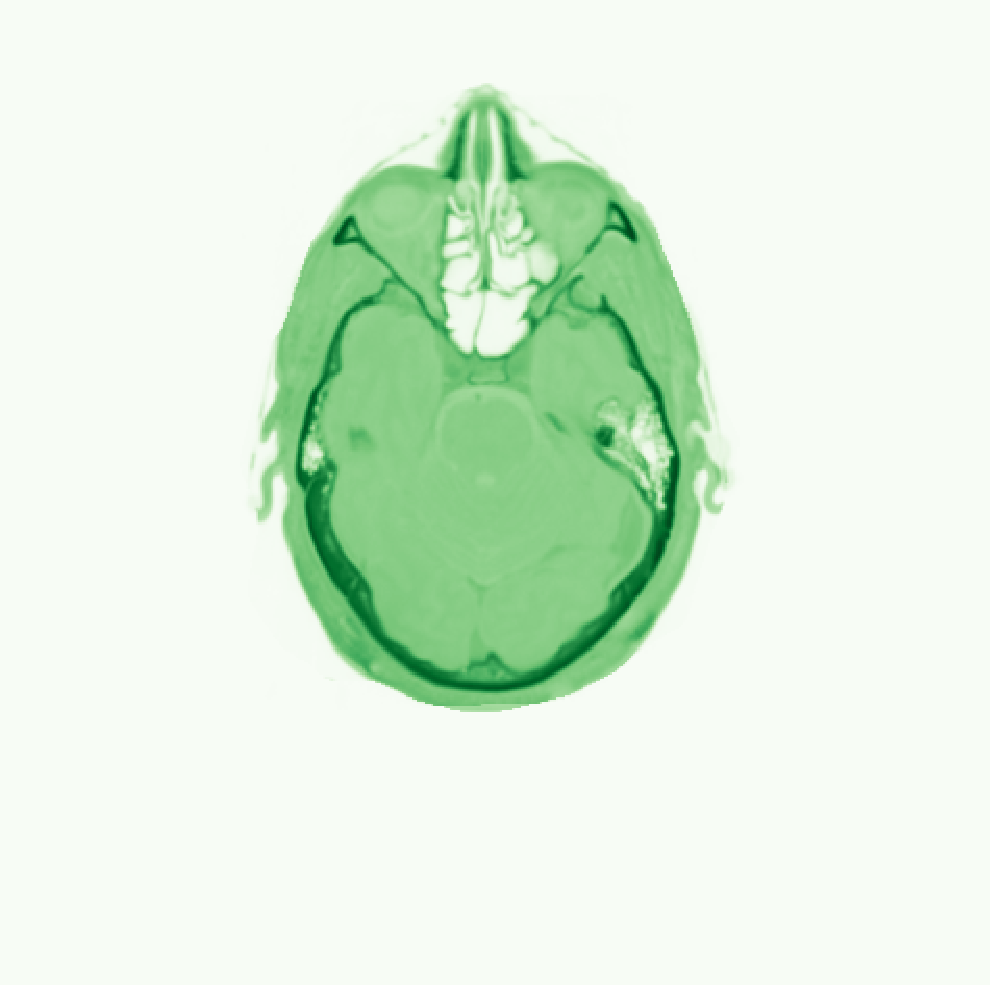}
        \caption{Overlay}
        \label{fig:subc}
    \end{subfigure}
    \hfill
    \begin{subfigure}[b]{0.24\textwidth}
        \centering
        \includegraphics[width=\textwidth]{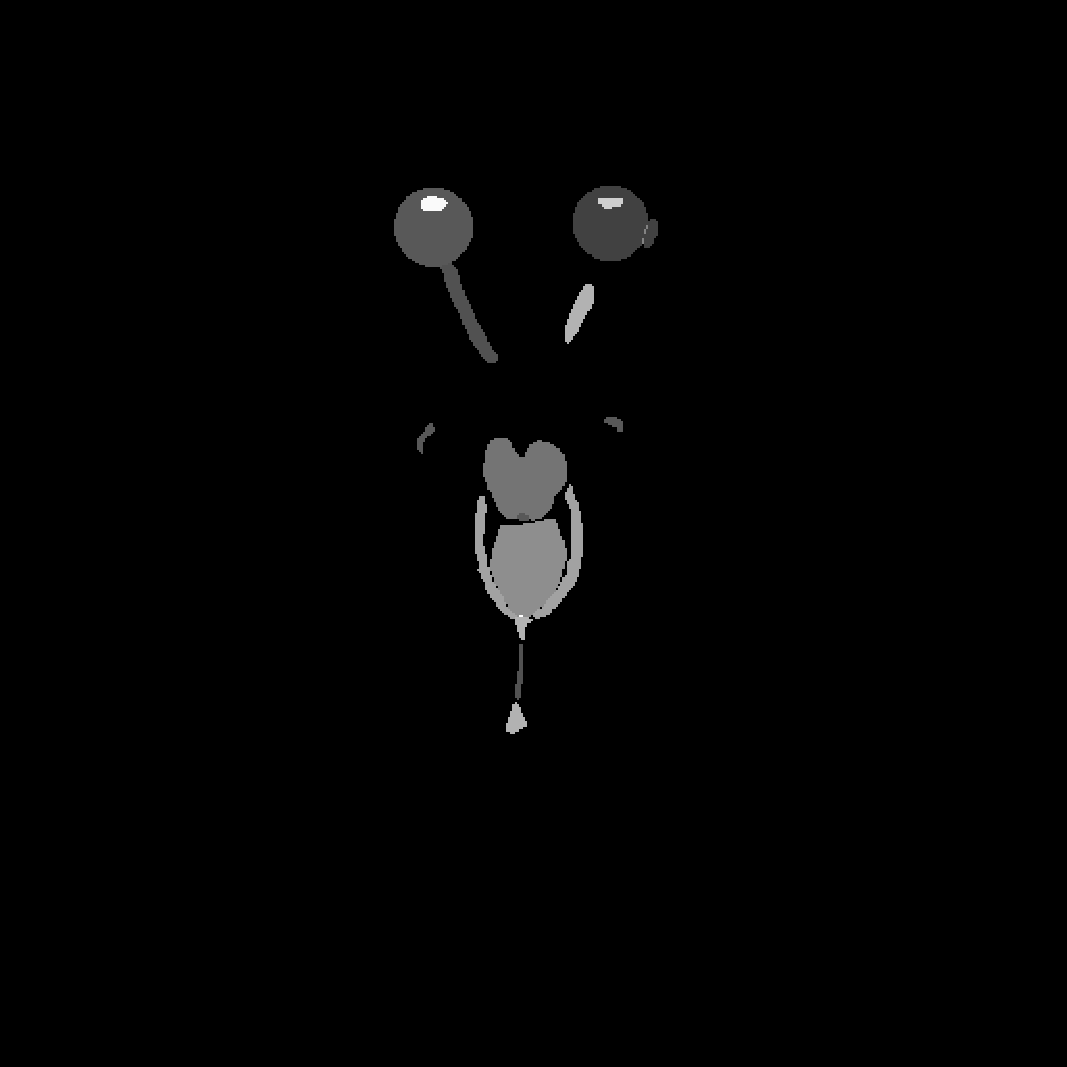}
        \caption{Contour map}
        \label{fig:subd}
    \end{subfigure}
    \vspace{-3mm}
    \caption{Sample subject slice depicting alignment and contours maps.}
    \label{fig:alignment}
\end{figure}

\vspace{-3mm}
As discussed in section 1, we used TCIA's \cite{clark2013cancer} GLIS-RT dataset \cite{susharina2021glioma, shusharina2020cross} that has paired CT and MR data available for 230 subjects. Manual structure delineations for various ROIs are provided at instance-level, particularly, RT targets including the gross tumor volume (GTV) and clinical target tolume (CTV), as well as organs-at-risk (OARs) such as the brainstem, optic chiasm, optic nerves, eyes, cochleae, and lacrimal glands. For the current study, our working dataset constitutes of CT/MR slice-wise pairings from 120 subjects after slice equalization to eliminate boundary equipment artifacts. Slice order is ensured for alignment consistency. To create matched pairs, the CT and MR scans from the identical patient are aligned and registered via rigid and affine transformation using \textit{Advanced Normalization Tools (ANTs)} \cite{avants2011reproducible}. Subsequently, the slice images are resampled to ensure the same voxel size. Finally, the contours of various ROIs are also overlayed to CT and MR slices using \textit{ImagePositionPatient} and \textit{PixelSpacing} data available in the dicom files. Post-alignment, the contours maps are saved as images where various contours appear as different grayscale shades (each ROI is assigned a specific shade). A sample of CT, MR, their overlay, and the corresponding contour map is shown in Figure \ref{fig:alignment}.
\vspace{-3mm}
\vspace{-5mm}
\noindent Paired CT and MR data ($I_{CT}/I_{MR}$) is initially preprocessed for centering and normalization in a batch-wise manner, and shuffled to construct train, test and validation splits for our experimental setup for training the two-stage network. We ensure independence between the training and test sets by performing a subject-level train-test split. Before training, slices are randomized across the working dataset (while preserving pair-wise CT and MR associations) to maximize model learning. 
\vspace{-5mm}
\subsection{Evaluation Metrics}
\vspace{-5mm}
\begin{table}[htbp]
\centering
\begin{adjustbox}{max width=\textwidth} 
\begin{tabular}{|c||>{\centering\arraybackslash}m{3.5cm}|>{\centering\arraybackslash}m{4cm}|>{\centering\arraybackslash}m{2.5cm}|>{\centering\arraybackslash}m{2.5cm}|}
\hline
\textbf{Metric} & \textbf{MSE} & \textbf{SSIM} & \textbf{MAE} & \textbf{PSNR} \\
\hline \hline
\textbf{Formulation} & $ \frac{1}{n}\sum_{i=1}^{n}(y_i - \widehat{y}_i)^2$ & $ \frac{(2\mu_x\mu_y + C_1)(2\sigma_{xy} + C_2)}{(\mu_x^2 + \mu_y^2 + C_1)(\sigma_x^2 + \sigma_y^2 + C_2)}$ & $\frac{1}{n}\sum_{i=1}^{n}|y_i - \widehat{y}_i|$  & $10\log_{10}\left(\frac{R^2}{\text{MSE}}\right)$ \\
\hline
\end{tabular}
\end{adjustbox}
\vspace{-3mm}
\caption{Metrics and their formulations used for evaluation. Abbreviations include Mean Square Error (MSE), Structure Similarity Index Metric (SSIM) \cite{wang2004image}, Mean Absolute Error (MAE), and Peak Signal-to-Noise ratio (PSNR) where $R$ = 1 for max-min normalized pixel values.}
\label{tab:metrics}
\end{table}
\vspace{-12mm}
\subsection{Experiments}
\vspace{-6mm}
\begin{table}[H]
\centering
\begin{tabular}{|c||c|l|l|l|l|}
\hline
\textbf{}                                                                       \textbf{Framework}             & \textbf{N} & \multicolumn{1}{c|}{\textbf{MSE}} & \multicolumn{1}{c|}{\textbf{SSIM}} & \multicolumn{1}{c|}{\textbf{MAE}} & \multicolumn{1}{c|}{\textbf{PSNR}} \\ \hline \hline
\multirow{2}{*}{\begin{tabular}[c]{@{}c@{}}$\widehat{Syn}_{MR}$ + Early Ctx\end{tabular}} & 32         &  \textbf{0.001407}                        &         \textbf{0.8781}                 &        \textbf{0.009235}                    &    \textbf{28.5171}                              \\ 
                                                                                             & 64         & 0.001414                          & 0.8658                          &  0.009419                          &  28.4955                                 \\ \hline
\multirow{2}{*}{\begin{tabular}[c]{@{}c@{}}$\widehat{Syn}_{MR}$ + Late Ctx \end{tabular}}  & 32         & 0.004086                           & 0.7540                           & 0.02292                          &   23.8870                                 \\ 
                                                                                             & 64         & 0.004191                          & 0.7168                            & 0.02387                           & 23.7768                                  \\ \hline
\multirow{2}{*}{$Syn_{MR}$ (Baseline)}                                                        & 32         & 0.013261                           & 0.6933                           & 0.08728                           &              18.7746                      \\ 
                                                                                             & 64         & 0.003934                                  &   0.7077                                 & 0.02467                                  &      24.0517                              \\ \hline
\end{tabular}
\caption{Quantitative evaluation of the (CTsMR) task with varying batch size, ($N$), indicating number of slices per batch of the GLIS-RT working dataset. We present weighted performance between the synthesized MR target and the corresponding ground truth MR images when training and testing with paired data. SSIM normalized to (0-1) and PSNR in dB. Best values per metric are shown in bold.}
\label{tab:results}
\end{table}

\vspace{-5mm}

\section*{Acknowledgements}

This work uses the Glioma Image Segmentation for Radiotherapy (GLIS-RT)
collection~\cite{susharina2021glioma, shusharina2020cross}, hosted by The
Cancer Imaging Archive~\cite{clark2013cancer} and generated with support from
the Therapy Imaging Program (TIP), funded by the Federal Share of program
income earned by Massachusetts General Hospital on C06 CA059267, Proton
Therapy Research and Treatment Center.


\end{document}